\documentclass[journal]{vgtc}                     

\onlineid{0}

\vgtccategory{Research}

\vgtcpapertype{please specify}

\title{TimeFolder: An Adaptive Compression Framework for Time-Oriented Data Visualization
}

\author{%
  \authororcid{Ut Gong}{0009-0009-9328-6311}, \authororcid{Tan Tang}{0000-0002-1825-0097}, Weichen Sun, Shuhan Liu, Yang Liu, and Yingcai Wu
}

\authorfooter{
\item Ut Gong is with Harvard John A. Paulson School Of Engineering And Applied Sciences. E-mail: ugong@g.harvard.edu.
\item
 Tan Tang and Weichen Sun are with Laboratory of Art and Archaeology Image, Zhejiang University. E-mail: {tangtan, weichensun}@zju.edu.cn.
\item Yang Liu is with Duke Kunshan University. E-mail: yang.liu2@dukekunshan.edu.cn.
\item Shuhan Liu and Yingcai Wu are with State Key Lab of CAD\& CG, Zhejiang University. E-mail: {shuhanliu, ycwu}@zju.edu.cn.
}

\abstract{
 Visualizing ultra-long time-oriented data presents challenges such as over-plotting and obscured patterns, while traditional compression techniques often fail to preserve critical visual details. To address these issues, we introduce TimeFolder, a general-purpose data compression framework grounded in the Minimum Description Length (MDL) principle. Unlike conventional approaches, TimeFolder treats compression as a visual communication task—minimizing visual loss while adapting flexibly to different visualization contexts.
 To demonstrate its general applicability, we define four Visual Information (VI) functions, each tailored to a specific visualization goal, showing how TimeFolder customizes compression based on analytical needs. We further evaluate the framework through two real-world case studies—airport scheduling and temperature trend analysis—comparing its performance against standard techniques such as PAA and RNNA.
 Our results show that TimeFolder consistently preserves essential visual patterns, enhancing interpretability without sacrificing efficiency through quantitative and qualitative case studies. 
 This work highlights a shift toward visualization-aware compression, offering a robust tool for making complex temporal data more accessible and meaningful across diverse domains.
}


\teaser{
  \centering
  \includegraphics[width=\linewidth]{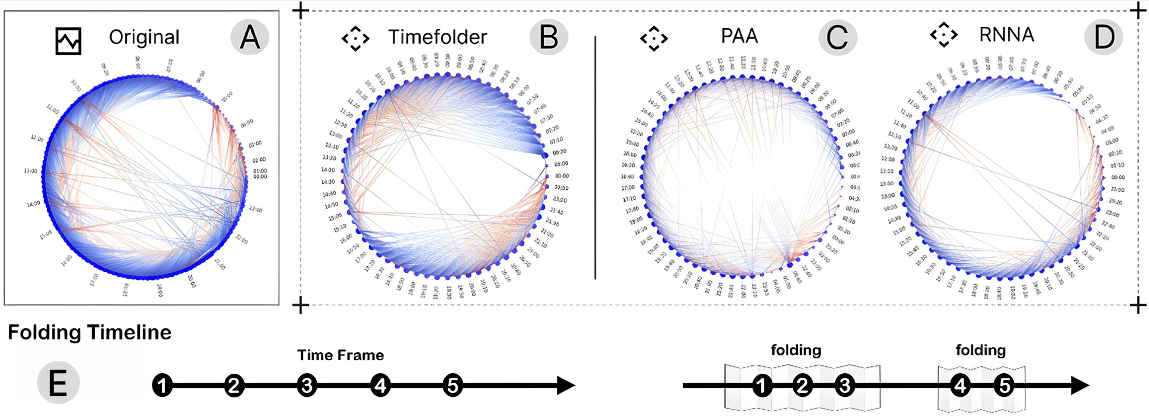}
  \caption{Comparative visualization of a week’s flight take-offs at a North American airport. (A) Original chord diagram using ten-minute intervals, (B) TimeFolder visualization highlighting key patterns, (C) PAA-compressed version, and (D) RNNA reconstruction. The upper row showcases each method’s ability to convey temporal trends and visual clarity. The lower illustration (E) demonstrates TimeFolder’s core mechanism: folding a timeline by iteratively condensing frames based on the Minimum Description Length (MDL) principle, balancing compactness with fidelity to the original data.
  }
  \label{fig:teaser}
}

\graphicspath{{figs/}{figures/}{pictures/}{images/}{./}} 

\usepackage{tabu}                      
\usepackage{booktabs}                  
\usepackage{lipsum}                    
\usepackage{mwe}                       

\usepackage{mathptmx}                  
\usepackage{times}
\usepackage{epsfig}
\usepackage{graphicx}
\usepackage{amsmath}
\usepackage{amssymb}
\usepackage{enumitem}
\usepackage{algorithm}
\usepackage{algorithmic}
\usepackage{booktabs} 
\usepackage{tabularx}
\usepackage{caption}  
\usepackage{array}    
\usepackage{color}
\usepackage{xcolor}

\begin{document}



\maketitle

\section{Introduction}

Time-oriented data, which captures both values and their timestamps, represents the nature of big data because they are always generated along time. \cite{aigner2011visualization}
With large volumes of such data, effective visualization tools are essential for deriving insights and predicting trends~\cite{aigner2007visual, offenwanger2023timesplines, wu2017ittvis, tkachev2019local}.
However, visualizing ultra-long time series remains a significant challenge due to the vast size and irregular temporal patterns. 
Dense data points often lead to over-plotting, hindering trend prediction and pattern identification. \cite{gschwandtner2012taxonomy, shen2006visualization, saraiya2005visualization}
The exponential growth of time-oriented data, particularly in fields such as climate science, financial analytics, and IoT sensor networks, has created an urgent need for advanced visualization techniques that can effectively distill meaningful patterns from overwhelming volumes of information. \cite{offenwanger2023timesplines,wu2017ittvis, fulda2015timelinecurator, tkachev2019local}
Traditional time series visualizations struggle when faced with datasets containing thousands or millions of data points, where visual clutter obscures the very insights analysts seek to discover. \cite{agrawal2015challenges}
This challenge is further compounded by the inherent complexity of temporal data, which often contains multiple scales of patterns, from microscopic fluctuations to long-term trends, all of which may hold analytical significance depending on the specific domain and research questions.\cite{shmulevich2000measures}

The fundamental tension in time-oriented data visualization lies in balancing information preservation with visual clarity. 
This dilemma is particularly pronounced in domains where both anomalies and trends carry significant analytical value, such as in cybersecurity monitoring, where both individual security events and broader attack patterns must be simultaneously visible to analysts.
Traditional methods, such as aggregation~\cite{liu2022visual}, sampling~\cite{yuan2020evaluation, pratt2002search, fink2003indexing}, and clustering~\cite{keogh2001dimensionality, lin2007experiencing}, are widely used to compress data and reduce its volume. 
While these methods are effective, they lack the flexibility to adapt to specific visualization needs. 
Each approach typically relies on a fixed focus, such as data reduction or smoothing, but does not prioritize visual patterns relevant to the user’s analytical goals. 
Conventional techniques use a one-size-fits-all model, neglecting the unique visual needs of methods from line charts to specialized formats like relationship graphs.
Furthermore, existing approaches often fail to optimize for the human perceptual system, which is particularly sensitive to certain visual patterns while being less responsive to others. 
An effective visualization system should leverage this knowledge to preserve perceptually significant patterns while compressing less significant details. 
Current methods typically operate on the data level without considering how transformations affect the final visual representation and the viewer's ability to extract meaningful insights.

To address these limitations, we propose TimeFolder, a visual summarization framework that employs the Minimum Description Length (MDL) principle to minimize visual loss.
TimeFolder focuses on customizing the visual information function (VI) based on the target pattern—such as increase, decrease, or regularity—by utilizing their appropriate representation in visualization techniques. 
These patterns may be conveyed through various visual elements like slope, color, tile size, or angle, depending on the specific method used. 
This allows TimeFolder to adaptively compress time-oriented data, preserving the most critical visual patterns for user analysis\footnote{A live demonstration of TimeFolder is available at \url{https://time-folder.vercel.app/}}. 
The contributions are summarized as:

\begin{enumerate}[leftmargin=*, topsep=-3pt, itemsep=-1pt]
\item \textbf{A flexible framework} based on MDL to minimize visual loss and adapt to various time-oriented data visualization needs.
\item \textbf{Three defined visual information functions (VI)} as examples, demonstrating how TimeFolder customizes the visualization based on different patterns.
\item \textbf{Two real-world case studies} showcasing TimeFolder’s practical applicability and benchmarking its performance against traditional methods across various visualization techniques.
\end{enumerate}

TimeFolder represents a significant advancement in time-oriented data visualization by providing a theoretical foundation for adaptive compression that prioritizes visual information over raw data preservation. By formalizing the concept of visual information through carefully designed VI functions, our approach bridges the gap between data science and human perception, offering a more intuitive and effective way to explore and understand complex temporal patterns across diverse application domains.

\section{RELATED WORK}
We examine research on data compression and visualization summarization for time-oriented data, with a focus on the applications of Minimum Description Length (MDL).

\subsection{Time-oriented Data Compression}
Compression of time-oriented data is crucial for handling ultra-long time series and is widely studied in database~\cite{gordevivcius2009parsimonious}, statistics~\cite{smith2002tutorial}, and signal processing~\cite{blalock2018sprintz}. These methods are generally classified into linear~\cite{rodeh1981linear, lelewer1987data} and nonlinear approaches~\cite{bach2015time}. Linear methods, such as uniform sampling~\cite{aastrom1969choice}, data aggregation~\cite{keogh2001dimensionality}, and symbolic representations like SAX~\cite{lin2003symbolic}, simplify time series by removing minor fluctuations. However, they risk smoothing out important details, limiting their ability to capture the full complexity of data, particularly in domains such as IoT, finance, and climate science where anomalies may contain critical insights.

Nonlinear methods, including discrete Fourier transform (DFT~\cite{chan1999efficient}, preserve essential data characteristics by focusing on significant patterns. While these methods are effective for anomaly detection~\cite{bach2015time}, they may obscure finer details when visualizing the data. Recent lossless compression algorithms like TSXor~\cite{bruno2021tsxor} exploit temporal redundancy through sliding windows, achieving superior compression ratios compared to methods like Facebook's Gorilla, though with slower encoding speeds. Autoencoders, such as RNNAs~\cite{sherstinsky2020fundamentals} and RCAs~\cite{Zhao2019CAE}, offer compact representations but may struggle with sharp transitions and require extensive training, leading to potential over-smoothing. TimeFolder addresses these limitations by optimizing data compression while preserving visual information, using the MDL principle to adapt to the complexities of the data through non-linear folding.

\subsection{Visual Summarization and MDL}
MDL is widely applied in pattern mining~\cite{Galbrun2022a, Fayyad1993a, Goebl2016a} and visualization~\cite{Liu2020a, Chen2018a, Chan2019a}. It selects the most efficient model for a dataset by minimizing description length, balancing information loss and visual clarity. The principle effectively selects models that minimize the combined length of the model description and the data encoded by the model, providing a theoretical foundation for balancing compression and information preservation. Notable methods include MeGS~\cite{Goebl2016a} for graph data and Sequence Synopsis~\cite{Chen2018a} for event sequences.

For time series visualization, techniques like Time Curves~\cite{bach2015time} and CloudLines~\cite{Krstajic2011} provide compact visualizations but are limited to specific data types or encounter overplotting issues with long time series. Traditional summarization methods often struggle due to overplotting and loss of critical patterns when handling extensive temporal data. TimeFolder innovates by redefining the MDL cost function to incorporate visual information functions (VI) that quantify the perceptual importance of data segments based on the target visualization and analytical goals. This approach bridges the gap between automated data reduction and interactive visual exploration, enhancing interpretability without overwhelming users with data. TimeFolder addresses these challenges by offering an adaptable framework that strikes a balance between data compression and visual clarity, supporting a wide range of visualization techniques, including those not typically utilized in professional settings.
\section{Problem Formulation and Framework}
Compressing data facilitates the analysis of complex time-oriented data without significant information loss. 
The MDL principle is essential here, balancing data compression and information preservation. 
Most methods overlook subsequent visualizations, but our goal is to reduce data complexity systematically while ensuring faithful visual representation. The key notations are shown in Table~\ref{tab:notations}.
\begin{table}
\centering
\small 
\begin{tabular}{|c|l|}
\hline
\multicolumn{1}{|c|}{Notations} & \multicolumn{1}{c|}{Descriptions} \\ \hline
$D$ & The given time-oriented data \\ \hline
$T$ & The original timeline including time points $\{t_{i}\}_{i=0}^{M-1}$ \\ \hline
$M$ & Total number of time points in the original timeline \\ \hline
$\tilde{t}_i$ & A time frame between $t_i$ and $t_{i+1}$ \\ \hline
$\tilde{T}$ & A folded timeline that satisfies $\tilde{T}\in T$ \\ \hline
$N$ & The number of time points in the folded timeline \\ \hline
$\tilde{t}_{i_j}$ & A time frame between $t_{i_j}$ and $t_{i_{j+1}}$ \\ \hline
$L(\cdot)$ & The function that quantifies description length \\ \hline
$VI(\cdot)$ & The function that measures visual information \\ \hline
$c_i$ & The numeric value of a time series at $t_i$ \\ \hline
$\mathbf{c_i}$ & The numeric values of multiple time series at $t_i$ \\ \hline
$e_i$ & The $i$-th symbol in a symbolic sequence \\ \hline
$\mathbf{e_i}$ & The symbols in symbolic sequences at $t_i$ \\ \hline
$w$ & The weight balancing visual clarity and completeness \\ \hline
\end{tabular}
\caption{Mathematical Notations}
\label{tab:notations}
\end{table}
\begin{figure*}[ht]
    \centering
    \includegraphics[width=0.98\linewidth]{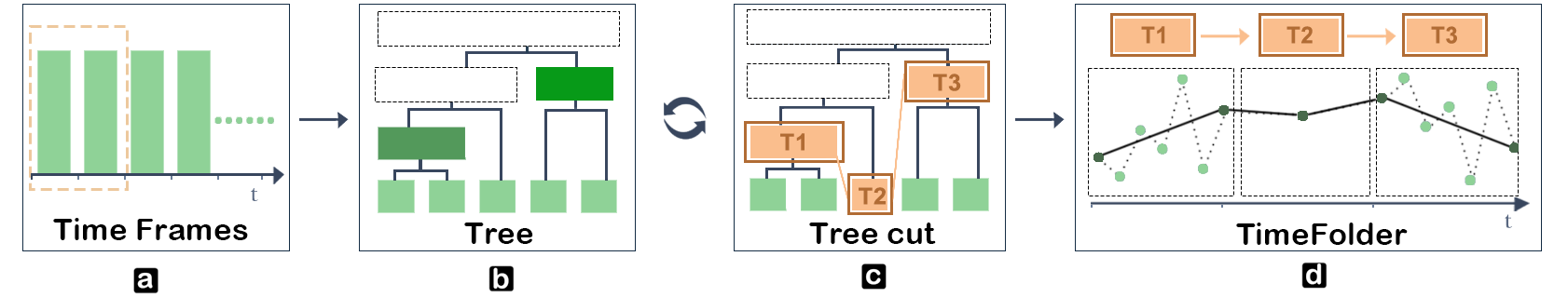}
    \caption{
Overview of the TimeFolder algorithm: (a) Fold redundant time frames (dashed lines) to reduce computational load; 
(b) Build a hierarchical tree by clustering based on MDL; 
(c) Determine the optimal tree cut to minimize description length; 
(d) Visualize the optimal tree cut, with each cut (orange rectangles) representing a sub-summary of the time series data.
    }
    \label{fig:hc_mdl}
\end{figure*}

\subsection{MDL Principle in Data Compression}

Data compression simplifies the analysis of complex time-oriented data while minimizing information loss. 
The MDL principle is key to balancing compression with information preservation, focusing on reducing data complexity without sacrificing visual accuracy. 

Introduced by Rissanen~\cite{Rissanen1983}, the MDL principle encodes data as binary sequences for efficient transmission. 
It identifies an optimal model $\overline{M}$ from a class $\mathcal{M}$ that succinctly represents a dataset $D$, minimizing the combined length of the model and the data it represents. 
In time-oriented data visualization, the MDL principle creates a folded timeline that preserves significant data while maintaining analytical integrity. 
The optimal model $\overline{M}$ minimizes:
\begin{equation}
\label{eq:MDL}
    L(\overline{M}, D) = L(\overline{M}) + L(D|\overline{M})
\end{equation}
where $L(\cdot)$ denotes the description length function, balancing model complexity and data representation.

\subsection{Application to Time-Oriented Data}

The MDL principle is effective for clustering time series~\cite{rakthanmanon2012} and summarizing event sequences~\cite{Chen2018a}. 
However, extending it to time-oriented data with varying complexity remains challenging. 
Time-oriented data, denoted as \(D\), consists of sequences at \(M\) discrete time points, forming the timeline \(T = \{t_{i}\}_{i=0}^{M-1}\), with each point \(t_i\) associated with numerical or categorical values. 
Our goal is to compress ultra-long time-oriented data while preserving its visual patterns. 
Besides compressing data linearly, we also provide \textbf{a folded timeline that unevenly visualizes time frames due to the nonlinear nature of information}, prioritizing significant time frames and hiding those with less ``visual information.'' 
Visual information, defined as the description length of a time frame, depends on specific visualization designs and tasks.

Assuming a folded timeline \(\tilde{T}\) consists of \(N\) specific time points \(\{t_{i_j}\}_{j=0}^{N-1}\), we define a folded time frame \(\tilde{t}_{i_j}\) as a visual aggregation of the consecutive time frames between \(t_{i_j}\) and \(t_{i_{j+1}}\). 
It is important to note that a folded timeline represents a selection of time points \(\{t_{i_j}\} \subset T\), with \(N \leq M\). 
We conceptualize a folded timeline as a visual tool that ``transmits'' time-oriented data to its audience (e.g., viewers). 
Consequently, we adapt Eq.~\ref{eq:MDL} into a visualization-centric MDL optimization problem by integrating an adjustable parameter \(w\), aiming to balance data representation and compression:

\begin{equation}
    \min_{\tilde{T} \subset T} L(\tilde{T}, D) = L(\tilde{T}) + w \cdot L(D|\tilde{T})
    \label{eq:op_goal}
\end{equation}

\subsection{Optimization for Various Visual Requirements}
To enhance user control over data compression and preservation, we introduce a controllable weight \(w\) that modifies \(L(D|\tilde{T})\). 
This allows users to adjust the visualization's folding rate. 
A lower value of \(w\) maintains more detail by reducing compression, while a higher value of \(w\) increases compression, simplifying visualization to highlight key time frames. 
This approach aligns the visualization with user preferences and facilitates interactive exploration of extensive time-oriented data.
The optimization of Eq.~\ref{eq:op_goal} is challenging for two reasons. 
First, the number of possible folded timelines $\tilde{T}$ grows exponentially with the set of time points $T$.
Second, the association between visualization and its description length $L$ is abstract and implicit. 
Additionally, visualization introduces uncertainty due to user-oriented perception and cognition, which must be excluded to obtain a well-defined visualization-tailored MDL.

We assume that there are $N$ time points in a folded timeline $\tilde{T}$ and $M$ time points in the entire timeline $T$. 
The possible maximum number of folded time frames can be easily calculated, which equals $M-N$. 
It is best known to use bits $log \sqrt{M-N+1}$ to describe each of the folded time frames~\cite{Li1995a}. 
Notice that $log$ is set to the base $2$ because the information is encoded in a binary sequence. 
Following the definition of a typical MDL problem~\cite{Veras2017a}, $L(\tilde{T})$ is calculated as

\begin{equation}
    L(\tilde{T}) = \frac{M-N}{2} log(M-N+1)
    \label{eq:mdl_model}
\end{equation}

Building on established MDL approaches~\cite{Li1995a,Veras2017a}, we assess \( L(D|\tilde{T}) \) by summing the description lengths for visual information at each folded time frame:

\begin{equation}
    L(D|\tilde{T}) = -\sum_{j=0}^N \log VI(\tilde{t}_{i_j})
    \label{eq:mdl_data}
\end{equation}

Here, \( VI(\cdot) \) represents the function for describing visual information requirements, which can be implemented specifically for different visualization scenarios. In such design, the optimization framework can flexibly adapt to any new visual function $VI(\cdot)$.

The optimization of Eq.\ref{eq:op_goal}, based on $L(\tilde{T})$ and $L(D|\tilde{T})$, aims to visually compress time-oriented data while preserving patterns. 
When no time frames are folded ($N = M$), Eq.\ref{eq:op_goal} depends solely on $L(D|\tilde{T})$, preserving original visual information. 
If all frames are folded ($N = 2$), $L(\tilde{T})$ is maximized, and $L(D|\tilde{T})$ minimized, leading to maximum compression but significant information loss.
Optimizing Eq.~\ref{eq:op_goal} balances $L(\tilde{T})$ and $L(D|\tilde{T})$, achieving an optimal trade-off between compression and information preservation.

\subsection{Visual Information (VI)}

Visual information (VI) is a critical concept in the TimeFolder framework, representing quantifiable visual content within a time frame. 
It is essential to measure and preserve visual patterns and insights in time-oriented data during the compression process. 
By defining specific VI functions, we ensure that significant visual aspects of the data are maintained, facilitating effective analysis and interpretation.
Our core idea is to employ Tamara Munzner’s theory of visual channels\cite{munzner2015visualization}, which serves as a foundation for understanding how data attributes can be encoded as visual properties such as \textit{position}, \textit{color}, \textit{shape}, and \textit{tilt}. 

Different visualization techniques require specialized VI functions to effectively capture their unique visual characteristics.

For line charts, which primarily convey trends through the slope between points, we define a sigmoid function that emphasizes significant changes:
\begin{equation}
    VI(\tilde{t}_{i_j})=\frac{1}{1+e^{c_{i_{j}}-c_{i_{j+1}}}}
    \label{eq:case1}
\end{equation}

For stacked graphs displaying multiple time series, we extend this approach to capture the collective behavior across all series:
\begin{equation}
    VI(\tilde{t}_{i_j}) = \frac{1}{1 + e^{-\left(\frac{1}{K}\sum_{k=1}^{K}(\mathbf{c}^{(k)}_{i_{j}} - \mathbf{c}^{(k)}_{i_{j+1}})\right)}}
\end{equation}

Extended Gantt charts, which often represent categorical data, use an entropy-based VI function:
\begin{equation}
    VI(\tilde{t}_{i_j})=\sum_k \mathbf{e}^{(k)}_{i_j} \cdot log(\mathbf{e}^{(k)}_{i_j})
\end{equation}

For relationship graphs visualizing connections between entities, we employ an entropy measurement based on probability distributions:
\begin{equation}
\begin{split}
    VI(\tilde{t}_{i_j}) = - \big(Pr^d(\tilde{t}_{i_j}) \cdot \log(Pr^d(\tilde{t}_{i_j})) + Pr^a(\tilde{t}_{i_j}) \cdot \log(Pr^a(\tilde{t}_{i_j})) \big)
\end{split}
\label{eq:case2}
\end{equation}

In these equations, $t$ represents time or a time frame, $c$ refers to values like temperature change or data points, $i$ and $j$ are indices for specific time frames or data points, with $i$ as the main index and $j$ as a sub-index. $K$ is the total number of time series or components in methods like stacked graphs, and $k$ is the index for individual time series within this set. For relationship graphs, $Pr^d$ and $Pr^a$ represent probabilities of specific events (such as departures and arrivals in the airport case study). Implementation details are shown in Algorithm \ref{alg:time-folder}.

Choosing and applying appropriate VI functions depends on the data’s nature and the analytical goals. By optimizing the description length of the compressed visualization using VI functions, TimeFolder balances data compression and visual information preservation, ensuring concise and informative visual summaries that enhance the effectiveness of time-oriented data visualization. Obviously, TimeFolder can flexibly adapt to any new specific visual requirement by just defining a new $VI(\cdot)$.

\begin{algorithm}[H]
\caption{TimeFolder}
\label{alg:time-folder}
\begin{algorithmic}[1]  
\STATE \textbf{Input:} Time-oriented data $D$ with time frames $\tilde{t}$, Integer $MAX\_ITER$, Functions: $generate\_random\_seeds$, $combine$
\STATE \textbf{Output:} A set of time points $best_t$ that minimizes Eq.~\ref{eq:op_goal}, minimum distance of the combination $min\_df$
\STATE $min\_dl \gets \sum L_{D|\tilde{T}}(\tilde{t})$
\STATE $best\_t \gets \tilde{t}$
\FOR{$i \gets 1$ \TO $MAX\_ITER$}
    \STATE $seeds \gets generate\_random\_seeds()$
    \STATE $folded \gets []$ \COMMENT{Empty list}
    \STATE $folding \gets []$ \COMMENT{Empty list}
    \FORALL{$(\tilde{t}_i, idx)$ \textbf{in} $\tilde{t}$}
        \IF{$idx \in seeds$}
            \IF{$folding \neq []$}
                \STATE $folded \gets folded + [combine(folding)]$
            \ENDIF
            \STATE $folding \gets [\tilde{t}_i]$
        \ELSE
            \STATE $temp \gets folding + [\tilde{t}_i]$
            \IF{$L_{D|\tilde{T}}(combine(temp)) < \sum L_{D|\tilde{T}}(temp)$}
                \STATE $folding \gets temp$
            \ELSE
                \STATE $folded \gets folded + [combine(folding)]$
                \STATE $folding \gets [\tilde{t}_i]$
            \ENDIF
        \ENDIF
        \IF{$idx = \text{lastIndex}(\tilde{t})$}
            \STATE $folded \gets folded + [combine(folding)]$
        \ENDIF
    \ENDFOR
    \STATE $\tilde{t} \gets folded$
    \STATE $dl \gets \sum L_{D|\tilde{T}}(folded)$
    \IF{$dl < min\_dl$}
        \STATE $min\_dl \gets dl$
        \STATE $best\_t \gets folded$
    \ENDIF
\ENDFOR
\RETURN $(best\_t, min\_dl)$
\end{algorithmic}
\end{algorithm}

\section{TimeFolder Implementation and Analysis}

This section introduces the TimeFolder algorithm, designed to visualize extensive time-oriented data sets through a non-linear approach by addressing the optimization challenge outlined in Eq.~\ref{eq:op_goal}. 
We propose a heuristic algorithm, supported by hierarchical clustering, to efficiently derive an optimal folded timeline.
Illustrated in Fig.~\ref{fig:hc_mdl}, our method clusters contiguous time frames to form a hierarchical tree structure. 
The crux of this process involves identifying the most advantageous tree cut, guided by the MDL principle. 
\begin{figure*}[h]
    \centering
    \includegraphics[width=0.98\linewidth]{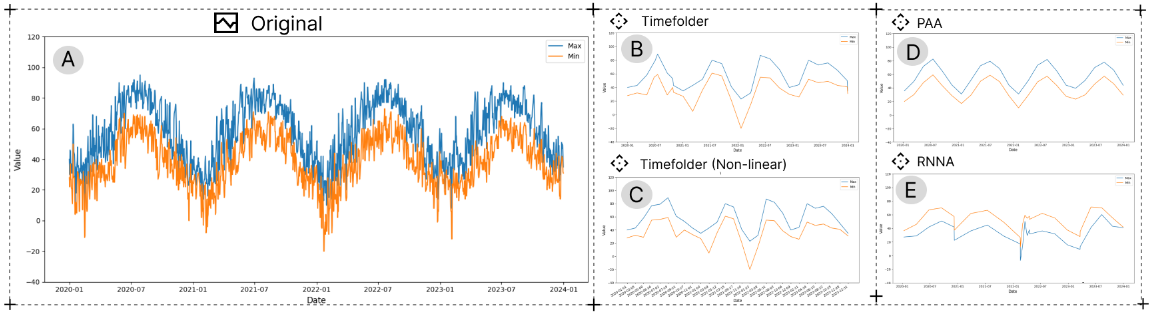}
    \caption{Visualization of daily high and low temperatures at Cornell (Jan 2022–Jan 2024): (A) original data, (B) TimeFolder compression, (C) non-linear TimeFolder, (D) PAA compression, (E) RNNA reconstruction capturing trends.}
    \label{fig:linechart}
\end{figure*}

\subsection{Time Complexity Analysis}
Searching for a folded timeline indicates a time partition, which divides the whole timeline in a top-down manner to solve Eq.~\ref{eq:op_goal}.
The time complexity of the top-down partition is $O(2^M)$.
If there are finite time points, the top-down partition is equivalent to the bottom-up clustering because a divided time segment can be obtained by combining corresponding time frames.

To improve time efficiency, we employ hierarchical clustering whose time complexity is $O(M^3)$.
After constructing a time tree, we can obtain a time partition by determining a suitable clustering level (see Fig.~\ref{fig:hc_mdl}b).
However, such an intuitive strategy may not be an optimum one in terms of the MDL principle.
Understandably, selecting time frames across different levels may produce a better result, or at least no worse than that of a certain level (see Fig.~\ref{fig:hc_mdl}c).
So far, we have formulated the problem of finding an optimum folded timeline into searching for the ``best'' tree cut.
A tree cut refers to a compact representation of tree-like data that indicates the compression distribution of leaf nodes.
If two adjacent time frames $[t_{j-1}, t_j]$ and $[t_{j}, t_{j+1}]$ are clustered, then they belong to the same parent node whose time frame is $[t_{j-1}, t_{j+1}]$.
High-level tree cuts indicate a high compression ratio, leading to the loss of perceived visual information.
The trade-off between compressing data and preserving visual information is equivalent to finding an optimum tree cut, at which the MDL principle can achieve. 

Understanding the limitations inherent in hierarchical clustering, especially its potential to incompletely explore the vast solution space defined by Eq.~\ref{eq:op_goal}, prompts us to adopt an innovative heuristic approach. 
This method utilizes the generation of random seeds to periodically restart the hierarchical clustering process, aiming to explore the solution landscape more thoroughly.
In addition, we introduce the concept of repetition number, denoted as \(P\), a pivotal user-controlled hyperparameter, to guide this exploration.

The genesis of random seeds within our methodology marks a strategic pivot towards embracing unpredictability and diversity in the folding process. 
These seeds, serving as the initial pivot points in the data sequence, ignite the folding of time frames from varied starting conditions. 
This infusion of randomness ensures that our approach does not merely iterate but explores, steering clear of the potential stagnation that a deterministic method might face. 
The exploration facilitated by random seeds is critical, allowing us to probe into the myriad folding configurations that might otherwise remain obscured.

Leveraging random seed generation, the ``repeat number'' \(P\) greatly enhances our exploratory process. 
Rather than mere repetition, each iteration involves a fresh cycle of folding the timeline with new random seeds, inviting exploration across possible configurations for more effective data visualization. 
The repeat number, \(P\), thus becomes a pivotal tool for users to modulate between computational efficiency and exploration depth. 
A higher \(P\) means thorough exploration at greater computational cost, while a lower \(P\) simplifies the process, possibly missing some optimal configurations. 
This balance allows for a tailored exploration approach, adapting to a variety of user needs.
Ultimately, this process achieves an overall time complexity of \(O(P*M^3)\), offering a practical, efficient solution for visual data compression and exploration, compared to exhaustive searches.

\subsection{Optimization Algorithm}

We propose a novel algorithm to solve Eq.~\ref{eq:op_goal}, which consists of mutually-enhancing stages, namely hierarchical clustering and description length minimization.
The hierarchy clustering establishes a tree of time frames, whose representative tree cut equals a time partition that minimizes Eq.~\ref{eq:op_goal}.
A tree-cut algorithm~\cite{Li1995a} is further adapted to find the minimum description length of the clustering tree.
In our algorithm, the tree-cut method not only processes the intermediate tree generated during the clustering process but also actively contributes to the tree construction based on the MDL principle.

\textbf{Description Length Minimization.}
To identify the optimal tree cut that minimizes Eq.~\ref{eq:op_goal}, we employ the FindMDL algorithm~\cite{Li1995a}, a method renowned for its effectiveness in this context. 
This algorithm conducts a depth-first traversal of the entire tree. 
At each parent node encountered, FindMDL evaluates and compares the description length of the node against that of its child nodes, utilizing Eq.~\ref{eq:op_goal} as the benchmark for this comparison. 
A unique aspect of FindMDL is its consideration of the model’s parameter description length—a factor not accounted for during the clustering phase. 
This distinction stems from the MDL principle's requirement to include the model's own description length in selecting the most efficient model. 
The clustering phase, focusing on tree construction, momentarily bypasses this consideration in favor of speed, laying the groundwork for the subsequent optimization process carried out by FindMDL.

\textbf{Hierarchy Clustering.}
The TimeFolder algorithm employs a hierarchical clustering approach to efficiently condense time-oriented data into a visually comprehensible format.
This method organizes time frames into a multi-level tree structure, allowing for a nuanced aggregation of data points based on their temporal proximity and similarity.
At the core of our algorithm lies the process of hierarchically clustering time frames. 
Each cluster, or node in the tree, represents a consolidation of adjacent time frames based on a defined distance metric, which is crucial for identifying and grouping similar data points. 
For instance, two adjacent time frames, $\tilde{t}_{j-1}$ and $\tilde{t}_j$, are evaluated for potential merging into a parent node $\tilde{t}_{j-1,j}$, effectively broadening the time window under consideration to $[t_{j-2},t_j]$. 
This clustering is iterative, with each newly formed cluster treated as a singular time frame for subsequent clustering at the next level, thus progressively reducing the dataset's complexity while maintaining its essential temporal characteristics.
The distance between clusters is quantitatively assessed using the description length function outlined in Eq.~\ref{eq:op_goal}. 
This metric serves a dual purpose: it not only measures the homogeneity within clusters but also aligns with our objective to minimize the overall description length of the dataset. 
A shorter description length implies closer similarity and, by extension, a preferable clustering decision. 
Our method innovates on traditional hierarchical clustering by allowing multiple clustering actions within a single level, contingent upon the potential for reducing the description length. 
This strategic deviation enhances both the algorithm's speed and its capacity to discern an optimal tree structure.
The TimeFolder algorithm, initiating with random seed generation for folding and iteratively refined as detailed in Section 4.1, seeks the optimal balance between data compression and information retention per the MDL principle. 
By implementing this algorithm, TimeFolder transforms complex, time-oriented datasets into simplified visual models that reveal underlying patterns and trends. 
This balanced fusion of hierarchical clustering and MDL optimization principles ensures that TimeFolder provides a robust framework for visualizing temporal data in a manner that is both insightful and accessible.

\section{Use Case Studies}
This section explores TimeFolder's application across four real-world scenarios, demonstrating its versatility in visualizing diverse time-oriented data through various techniques. 
Central to these demonstrations is the practical application of the visual information functions (VI) defined in Section 3.4. 
Utilizing both widely-used methods like line charts and specialized formats such as Gantt charts and relationship graphs, these case studies show how TimeFolder transforms complex data into accessible visual narratives. 
It offers customizable solutions for a range of visualization techniques, including those less commonly explored but valuable in professional contexts.

Each use case illustrates how the VI functions quantify visual information within specific visualization contexts, showing TimeFolder's ability to distill complex datasets into insightful visual summaries. 
This underscores TimeFolder's effectiveness and versatility in revealing critical data insights, such as trends and outliers, across varied data types.

\subsection{Line Chart}

Line charts are indispensable for delineating trends and shifts within time-oriented data~\cite{Wang2018linechart,jones2016}.
Nevertheless, the common challenge of overplotting in dense datasets can veil critical insights, complicating tasks such as analyzing temperature fluctuations and the stock market.

\textbf{Temperature Analysis for Wildfire Prevention.}

In the context of wildfire prevention, the New York State government engages in a critical analysis of temperature data from the Cornell site, spanning January 2022 to January 2024. 
These data are pivotal for understanding and mitigating the risks of wildfires, with tasks centered on identifying significant temperature fluctuations that could signal potential fire outbreaks. 
The aim is to transform the collected temperature readings into actionable strategies for fire prevention.

Addressing the visualization challenge posed by the dense dataset calls for a design that reveals underlying data patterns critical for identifying wildfire risks. 
Conventional line charts often suffer from overplotting, which camouflages essential transitions in data, diminishing their analytical value. 
To counter this, we apply TimeFolder using the line chart VI function (Equation \ref{eq:case1}) defined in Section 3.4, which focuses on the rate of change in temperature data.

In this use case, we visualize both maximum and minimum temperatures to capture a comprehensive picture of temperature fluctuations that may influence wildfire risks. 
This necessitates considering the collective behavior of multiple time series, leveraging the VI function's ability to capture significant shifts in temperature while minimizing noise from less pronounced changes.

By distorting the time axis, TimeFolder visualization removes the clutter caused by over-plotting and emphasizes key event transitions more effectively. 
This allows for a clearer understanding of important patterns, such as the smooth decline of the minimum temperature towards the end and the sharp drop in the middle, which were masked in the original chart. 
As a result, TimeFolder helps identify and mitigate potential fire threats more proactively by highlighting trends that would otherwise go unnoticed in traditional visualizations. 
\begin{table*}[h]
    \centering
    \begin{tabular}{lcccc}
        \toprule
        \textbf{Method} & \textbf{Run Time (s)} & \textbf{Folded Timeline Length} & \textbf{Folding Rate (\%)} & \textbf{Parameters} \\
        \midrule
        \textbf{TimeFolder} & 0.20  & 23 & 1.57 & weight = 3 \\
        \textbf{PAA}        & 0.33  & 24 & 1.64 & window\_size = 63 \\
        \textbf{RNNA}       & 1.85  & 25 & 1.71 & rae\_len = 5, max\_deviation = 0.9 \\
        \bottomrule
    \end{tabular}
    \caption{Comparison of TimeFolder, PAA, and RNNA in terms of runtime, folded timeline length, folding rate, and parameters used in Line Chart Visualization.}
    \label{tab:ts_exp}
\end{table*}

We also introduce a nonlinear perspective(Fig.~\ref{fig:linechart}C) with a collapsed timeline. 
This representation intentionally distorts the time axis to ensure uniform spacing between data points, shifting the focus from the precise time intervals between events to the events themselves. 
This approach facilitates the identification of patterns where the sequence of occurrences is more analytically significant than their exact timing, providing a fresh perspective on the data. 
For example, between June 26 and July 19, 2020, the linear visualization in TimeFolder suggests a sharp increase, implying a significant change. 
However, the nonlinear distribution reveals that this rise is more gradual than it initially appears, and similarly, the decrease observed in late December 2023 is less steep. 
This alternative view highlights subtle trends that might be overlooked in a linear time representation, offering deeper insights into the underlying data.
TimeFolder preserves essential details, avoids data loss, and offers a clearer, more accurate analysis compared to the other methods.

\subsection{Relationship Graph}
\begin{table*}[t]
    \centering
    \begin{tabular}{lcccc}
        \toprule
        \textbf{Method} & \textbf{Run Time (s)} & \textbf{Folded Timeline Length} & \textbf{Folding Rate (\%)} & \textbf{Parameters} \\
        \midrule
        \textbf{TimeFolder} & 0.048 & 60 & 46.5 & weight = 18 \\
        \textbf{PAA}        & 0.87  & 65 & 50   & window\_size = 2 \\
        \textbf{RNNA}       & 1.38  & 60 & 46.5 & max\_deviation = 1, rae\_len = 20 \\
        \bottomrule
    \end{tabular}
    \caption{Comparison of TimeFolder, PAA, and RNNA in terms of runtime, folded timeline length, folding rate, and parameters used in Relationship Graph Visualization.}
    \label{table:ng_exp}
\end{table*}
Relationship graphs, though not a traditional format for time-oriented data, can uniquely represent temporal relationships through circular layouts, with nodes symbolizing time points and edges denoting the relationships between these points. \cite{hadlak2015survey}
We include a sample case utilizing a relationship graph to showcase TimeFolder's flexibility and its ability to adapt to various visualization methods.

\textbf{Refining Airport Scheduling with TimeFolder's Analytical Insight.}
To elevate the efficiency of airport scheduling, our focus shifts to a detailed dataset from a prominent North American airport, chronicling a week's worth of flight operations.
This dataset meticulously records every take-off over seven days, with time slots divided into ten-minute intervals, spanning from 00:00 to 23:50 each day.
Such granular data is instrumental in shedding light on the daily rhythm of airport activities, offering a window into the operational dynamics at play.
The challenge lies in distilling this voluminous information into actionable insights, particularly in identifying patterns of flight departures and arrivals that could significantly impact the optimization of airport traffic management.

To enhance the visualization of flight operations, we employ the relationship graph VI function \ref{eq:case2} defined in Section 3.4, which uses entropy to quantify the visual information in the departure and arrival patterns. The color hue serves as a visual channel, with blue representing departures and red representing arrivals, effectively distinguishing these two critical aspects of flight operations.

\subsection{Parameter Tuning for Performance and Visual Integrity}

The calculation of the average folding rate and runtime for each scenario provides a reliable basis for our performance assessment. 
The determination of weights and iterations in TimeFolder's performance analysis is carefully calibrated to strike a balance between achieving succinct data compression and maintaining the integrity and clarity of the visual representation. 
We begin by testing weights from large to small values, aiming to achieve the most compact representation of the data while avoiding any visual distortion that could misrepresent the underlying patterns. 
Concurrently, we determine the optimal number of iterations by incrementally increasing them from a small baseline, to maximize efficiency.
\section{Evaluation}

To validate TimeFolder's effectiveness beyond our theoretical framework and implementation, we conducted both a qualitative expert evaluation and a quantitative performance analysis. 
This comprehensive evaluation approach allows us to assess TimeFolder's practical utility for data analysis tasks while also measuring its computational efficiency compared to traditional methods.

\subsection{Expert Evaluation}
\subsubsection{Evaluation Methodology}
We recruited four experts—two industry professionals in visualization design and two visualization researchers—each with over three years of experience and confidence in interpreting charts for weather forecasting and flight scheduling. Experts were compensated \$10 for sessions lasting under 30 minutes. 
During the evaluation, they reviewed visualizations from two case studies (Temperature Analysis and Airport Scheduling) in four formats: the original, TimeFolder compression, PAA compression, and RNNA reconstruction.
Experts evaluated each visualization across five dimensions using a 7-point Likert scale: 
\begin{itemize}
    \item \textbf{Pattern Preservation}: Assesses how well key temporal patterns from the original data are maintained.
    \item \textbf{Insight Discovery}: Measures how effectively the method enables the identification of actionable insights.
    \item \textbf{Visual Clarity}: Evaluates the clarity of the presented information.
    \item \textbf{Detail Retention}: Examines how well important details and outliers are preserved.
    \item \textbf{Overall Usefulness}: Reflects the visualization’s practical value in real-world analytical contexts.
\end{itemize}
The experts were not informed about which method generated each visualization to eliminate potential bias, and the visualizations were presented in a randomized order.

\subsubsection{Qualitative Feedback}
The experts provided specific qualitative feedback about TimeFolder's advantages over original visualizations and competing methods. 
For the temperature analysis case, they particularly noted TimeFolder's ability to balance detail preservation with visual clarity:
"TimeFolder successfully captures both the smooth decline of the minimum temperature towards the end and the sharp lowest temperature of both maximum and minimum values in the middle, where PAA and RNNA each fail on one." 
This observation highlights TimeFolder's unique capability to maintain critical extreme values while still providing a coherent visual narrative of the overall temperature trends.
For the relationship graph visualization, experts emphasized TimeFolder's effectiveness in highlighting operationally significant patterns:
"The condensed radial timeline method efficiently captures the spikes in departures between 6 AM to 10 AM and 4 PM to 8 PM, while arrivals are most frequent between 10 AM to 2 PM and 8 PM to midnight." 
They noted that this pattern identification would be directly applicable for airport scheduling optimization, demonstrating TimeFolder's practical utility.

When asked about TimeFolder compared to traditional methods, experts highlighted three key advantages:
\begin{itemize}
    \item \textbf{Critical Event Preservation}: \emph{TimeFolder maintains extreme values and transition points that are often lost in traditional compression methods.}
    \item \textbf{Visual Decluttering}: \emph{TimeFolder removes visual noise while keeping the essential pattern structure intact, making it easier to identify meaningful trends.}
    \item \textbf{Analytical Focus}: \emph{The distortion of the time axis in TimeFolder helps highlight the most analytically important segments of the data, directing attention to where it matters most.}
\end{itemize}

\subsubsection{Quantitative Expert Assessment}
\begin{figure*}[h]
    \centering
    \includegraphics[width=0.98\linewidth]{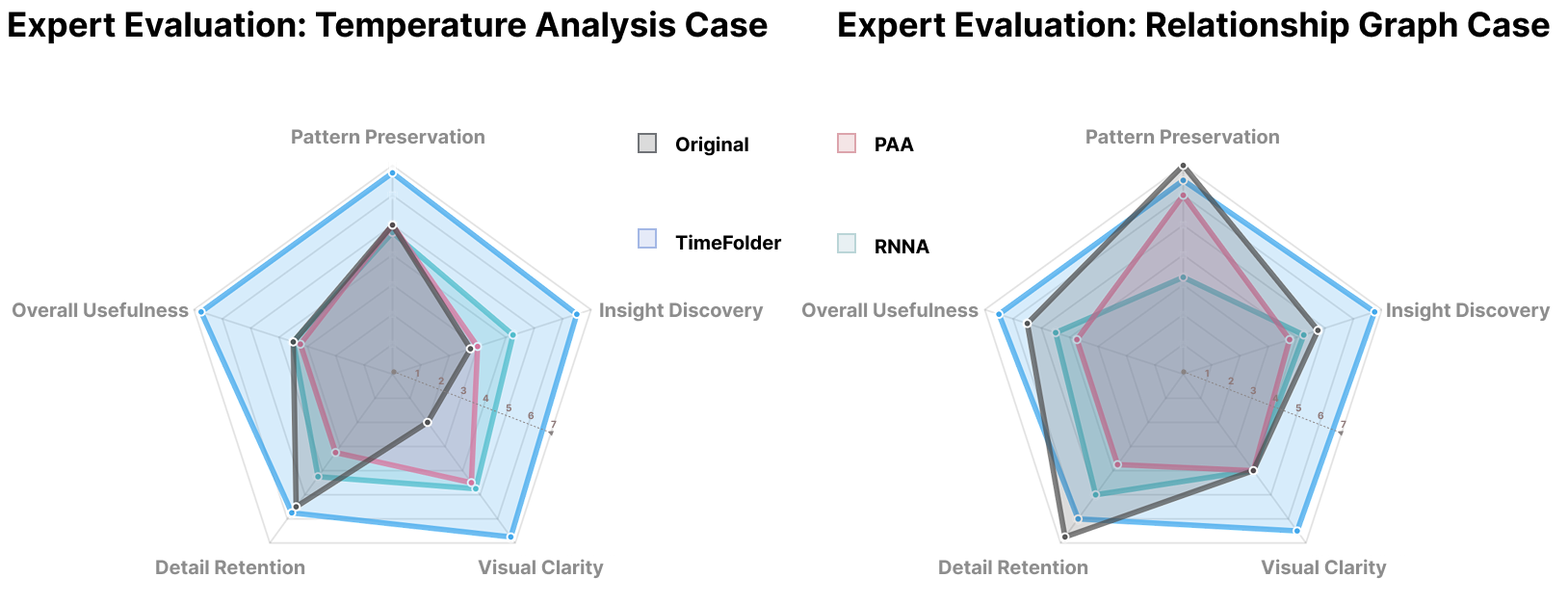}
    \caption{Expert evaluation results for two case studies: Temperature Analysis (left) and Relationship Graph (right). Each radar chart shows the average ratings (on a 7-point Likert scale) across five dimensions: Pattern Preservation, Insight Discovery, Visual Clarity, Detail Retention, and Overall Usefulness. TimeFolder consistently demonstrates balanced performance and outperforms other methods in key dimensions such as Visual Clarity and Overall Usefulness.}
    \label{fig:eva_res}
\end{figure*}

Figure~\ref{fig:eva_res} presents the average expert ratings across five evaluation dimensions for each visualization method in both case studies. 
The radar charts illustrate that TimeFolder consistently achieves a balanced performance across dimensions, outperforming baseline methods in several key areas.

In the Temperature Analysis case, TimeFolder received the highest ratings in Visual Clarity (6.5) and Insight Discovery (6.75), while maintaining strong performance in Pattern Preservation (6.5) and Overall Usefulness (6.25). 
In contrast, PAA and RNNA scored lower across most dimensions, especially in Detail Retention (3.75 and 5.0, respectively). 
Although the original visualization excelled in Pattern Preservation (7.0), it lagged in Visual Clarity (4.0) due to visual clutter.

For the Relationship Graph case, TimeFolder again led in Overall Usefulness (6.75), Visual Clarity (6.75), and Insight Discovery (6.5). 
The original visualization scored relatively low, particularly in Visual Clarity (2.0) and Insight Discovery (2.75), while RNNA and PAA showed moderate but inconsistent performance across all dimensions.

These results suggest that TimeFolder effectively balances clarity, insightfulness, and information preservation, making it particularly useful in complex time-series visualization tasks.

\subsection{Trend Preservation Analysis}
In addition to expert evaluations, we conducted a manual inspection and statistical summarization of the original datasets to verify whether TimeFolder’s compressed visualizations accurately captured the key temporal trends. 
For both case studies—temperature analysis and flight scheduling—we compared TimeFolder’s selected segments with the actual distributions and fluctuations in the raw data.

For the temperature dataset, TimeFolder reliably retained key inflection points, such as the mid-period temperature drop and end-period recovery. 
These trends were consistent with the daily high/low sequences found in the original data, indicating that TimeFolder’s selections reflected genuine climatic shifts rather than compression artifacts.

Similarly, for the airport scheduling dataset, the condensed output successfully emphasized periods with the highest take-off frequency. 
These periods directly aligned with peaks observed in the original flight logs. 
Notably, no critical event (e.g., mass departure surge or off-peak transition) was omitted in the folded timeline, affirming that TimeFolder preserved both trend fidelity and temporal diversity.

\subsection{Performance Evaluation}
Beyond qualitative assessment, we evaluated TimeFolder's computational efficiency against PAA and RNNA. 
All tests were conducted on a MacBook Pro 2021 with an Apple M1 Max chip and 32GB of RAM, using Python implementations of each algorithm. 
Each experiment was repeated five times to ensure consistency, and we report the average runtime and compression metrics.

\subsubsection{Runtime Comparison}
As shown in Tables \ref{tab:ts_exp} and \ref{table:ng_exp}, TimeFolder consistently outperforms competing methods in terms of computational efficiency.
For the line chart visualization (Table \ref{tab:ts_exp}), TimeFolder completed the compression in just 0.20 seconds, compared to 0.33 seconds for PAA and 1.85 seconds for RNNA. 
This performance advantage becomes even more pronounced in the relationship graph visualization (Table \ref{table:ng_exp}), where TimeFolder's runtime of 0.048 seconds is approximately 18 times faster than PAA (0.87 seconds) and 29 times faster than RNNA (1.38 seconds).
This significant runtime advantage makes TimeFolder particularly suitable for interactive visualization environments where responsiveness is critical, such as dashboard applications or real-time data monitoring systems.

\subsubsection{Compression Efficiency}
To ensure a fair comparison of compression performance, we adjusted the parameters of each method to achieve similar folded timeline lengths. 
As shown in Tables \ref{tab:ts_exp} and \ref{table:ng_exp}, all three methods achieved comparable folding rates, with TimeFolder at 1.57\% and 46.5\% for the line chart and relationship graph visualizations, respectively.

\subsection{Discussion of Evaluation Results}
The combined qualitative and quantitative evaluation results reveal several key insights about TimeFolder's effectiveness:

\begin{itemize}
  \item \textbf{Balanced Preservation}: TimeFolder successfully balances between preserving critical details and providing a clear overview of temporal patterns. This balance is particularly valuable in domains where both outliers and trends carry significant analytical importance.
  \item \textbf{Computational Efficiency}: TimeFolder's superior runtime performance makes it practical for real-world applications, especially those involving large datasets or requiring interactive response times.
  \item \textbf{Visualization-Aware Compression}: By explicitly incorporating visual information functions into its compression algorithm, TimeFolder preserves elements that are most important for human visual perception and analytical tasks.
  \item \textbf{Domain Adaptability}: The experts' positive assessment of TimeFolder across two very different case studies (temperature analysis and airport scheduling) demonstrates its flexibility and adaptability to diverse application domains.
\end{itemize}

These findings validate our approach and demonstrate that TimeFolder's prioritization of visual information rather than pure data preservation results in more effective visualizations for analytical purposes. 
The combination of perceptual effectiveness and computational efficiency positions TimeFolder as a valuable tool for time-oriented data visualization across a wide range of application domains.
\section{Discussion}
TimeFolder introduces a novel approach to visualizing time-oriented data by emphasizing the management of visual information's clarity and complexity, grounded in Tamara Munzner's theory of visual channels. 
Diverging from traditional data compression methods that mainly aim to simplify data, TimeFolder folds timelines by quantifying and considering low-level visual information to adaptively compress the timeline for a variety of visualizations.
This approach not only enhances traditional techniques but integrates and extends the application of Piecewise Aggregate Approximation (PAA), a commonly used baseline in data compression.

Mathematically, PAA can be seen as a specific instance within the TimeFolder framework. PAA represents a simple, predetermined tree structure in the vast forest of potential data representations that TimeFolder explores. 
TimeFolder's algorithm, by contrast, is designed to navigate through all possible tree structures, identifying the most effective way to compress and present data based on the principle of visual information. 
This capability to explore and optimize across a broader spectrum of representations allows TimeFolder to surpass PAA's limitations, offering a more flexible and comprehensive approach to data summarization.
Positioning PAA within its methodology highlights TimeFolder's ability to customize timeline compression according to the diverse needs of different visualizations, ensuring that time-oriented data is presented with maximal clarity, insight, and analytical utility.

The implications of TimeFolder extend beyond the technical achievement of data visualization; they penetrate the practicalities of temporal analysis across diverse platforms. 
Notably, TimeFolder paves the way for creating compact yet informative displays on constrained screens, such as those found on wearable devices like the Apple Watch. 
This adaptability underscores TimeFolder's potential to enhance the accessibility and comprehensibility of time-series data in everyday applications, bringing intricate temporal patterns within the grasp of users in real-time scenarios.

TimeFolder's handling of visual complexity and its alignment with cognitive processes represent a significant shift toward making time-oriented data more intuitive and insightful. 
By viewing data through the lens of visual channels, TimeFolder goes beyond mere simplification to transform data into narratives that resonate with human perception, allowing users to uncover patterns previously hidden in complexity. 
Integrating the idea of "data as a language," where VI functions act as "grammar rules" for assembling data "sentences," deepens our engagement with data as a communicative medium, emphasizing the power of arrangement and presentation in shaping interpretation.

TimeFolder proposes a unified theoretical framework that standardizes the approach to time-oriented data analysis. 
By delineating the Visual Information (VI) functions specific to varied visualization tasks, TimeFolder facilitates a modular ecosystem conducive to reuse across different applications. 
This ecosystem encourages the sharing and adaptation of VI functions, promoting a collaborative environment where insights from one domain can inform and enhance visual summarization techniques in another. 
This ecosystem promotes innovation and hastens the adoption of visual data analysis best practices.

Despite its novel approach and broad applicability, TimeFolder is not without its limitations. 
The optimization process within TimeFolder is notably influenced by the value range of the time series under consideration. 
In instances where extreme values or outliers are present, the overall optimization could skew, potentially affecting the fidelity of the visual summary. 
To mitigate this, a divide-and-conquer strategy could be implemented, segmenting the dataset into manageable portions for optimization before integrating the results into a cohesive visual narrative. 
This approach could enhance the robustness of TimeFolder, ensuring that it delivers accurate and insightful visual summaries across a spectrum of datasets with varying characteristics.

TimeFolder's flexibility raises important ethical considerations in data visualization. Misuse could lead to oversimplified or misrepresented narratives, particularly with complex data. 
Designers must craft VI functions and interpret visuals responsibly to maintain data integrity. Transparency in methods and discussions on visualization limits and assumptions are crucial for ethical practice.

\section{Conclusion}

TimeFolder advances time-oriented data visualization by transforming complex temporal datasets into clear, insight-rich narratives. 
Unlike traditional compression, it treats data reduction as visual communication, guided by the Minimum Description Length principle and a model of visual perception.
Its core innovation is the use of Visual Information (VI) functions that adaptively highlight key patterns, bridging computational efficiency with human cognition. 
TimeFolder offers a domain-agnostic method for timeline compression, a novel approach to preserving visual meaning, and has proven applicability across domains like climate data and airport scheduling.
Future directions include smarter VI functions using machine learning and applications in new temporal data domains. 
Ultimately, TimeFolder redefines visualization as a dynamic process for insight generation, supporting better decision-making in fields such as urban planning, finance, and science.

\newpage
\bibliographystyle{abbrv-doi-hyperref}

\bibliography{template}

\begin{thebibliography}{10}

\bibitem{agrawal2015challenges}
R.~Agrawal, A.~Kadadi, X.~Dai, and F.~Andres.
\newblock Challenges and opportunities with big data visualization.
\newblock In {\em Proceedings of the 7th International Conference on Management
  of computational and collective intElligence in Digital EcoSystems}, pp.
  169--173, 2015.

\bibitem{aigner2007visual}
W.~Aigner, S.~Miksch, W.~M{\"u}ller, H.~Schumann, and C.~Tominski.
\newblock Visual methods for analyzing time-oriented data.
\newblock {\em IEEE transactions on visualization and computer graphics},
  14(1):47--60, 2007.

\bibitem{aigner2011visualization}
W.~Aigner, S.~Miksch, H.~Schumann, and C.~Tominski.
\newblock {\em Visualization of time-oriented data}, vol.~4.
\newblock Springer, 2011.

\bibitem{aastrom1969choice}
K.~J. {\AA}str{\"o}m.
\newblock On the choice of sampling rates in parametric identification of time
  series.
\newblock {\em Information Sciences}, 1(3):273--278, 1969.

\bibitem{bach2015time}
B.~Bach, C.~Shi, N.~Heulot, T.~Madhyastha, T.~Grabowski, and P.~Dragicevic.
\newblock Time curves: Folding time to visualize patterns of temporal evolution
  in data.
\newblock {\em IEEE transactions on visualization and computer graphics},
  22(1):559--568, 2015.

\bibitem{blalock2018sprintz}
D.~Blalock, S.~Madden, and J.~Guttag.
\newblock Sprintz: Time series compression for the internet of things.
\newblock {\em Proceedings of the ACM on Interactive, Mobile, Wearable and
  Ubiquitous Technologies}, 2(3):1--23, 2018.

\bibitem{bruno2021tsxor}
A.~Bruno, F.~M. Nardini, G.~E. Pibiri, R.~Trani, and R.~Venturini.
\newblock Tsxor: A simple time series compression algorithm.
\newblock In {\em String Processing and Information Retrieval: 28th
  International Symposium, SPIRE 2021, Lille, France, October 4--6, 2021,
  Proceedings 28}, pp. 217--223. Springer, 2021.

\bibitem{Chan2019a}
G.~Y.-Y. Chan, P.~Xu, Z.~Dai, and L.~Ren.
\newblock {ViBr}: {Visualizing} {Bipartite} {Relations} at {Scale} with the
  {Minimum} {Description} {Length} {Principle}.
\newblock {\em IEEE Transactions on Visualization and Computer Graphics},
  25(1):321--330, 2019.

\bibitem{chan1999efficient}
K.-P. Chan and A.~W.-C. Fu.
\newblock Efficient time series matching by wavelets.
\newblock In {\em Proceedings 15th International Conference on Data Engineering
  (Cat. No. 99CB36337)}, pp. 126--133. IEEE, 1999.

\bibitem{Chen2018a}
Y.~Chen, P.~Xu, and L.~Ren.
\newblock Sequence {Synopsis}: {Optimize} {Visual} {Summary} of {Temporal}
  {Event} {Data}.
\newblock {\em IEEE Transactions on Visualization and Computer Graphics},
  24(1):45--55, 2018.

\bibitem{Fayyad1993a}
U.~M. Fayyad and K.~B. Irani.
\newblock Multi-{Interval} {Discretization} of {Continuous}-{Valued}
  {Attributes} for {Classification} {Learning}.
\newblock In {\em Proceedings of {International} {Joint} {Conference} on
  {Artificial} {Intelligence}}, pp. 1022--1029, 1993.

\bibitem{fink2003indexing}
E.~Fink, K.~B. Pratt, and H.~S. Gandhi.
\newblock Indexing of time series by major minima and maxima.
\newblock In {\em SMC'03 Conference Proceedings. 2003 IEEE International
  Conference on Systems, Man and Cybernetics. Conference Theme-System Security
  and Assurance (Cat. No. 03CH37483)}, vol.~3, pp. 2332--2335. IEEE, 2003.

\bibitem{fulda2015timelinecurator}
J.~Fulda, M.~Brehmer, and T.~Munzner.
\newblock Timelinecurator: Interactive authoring of visual timelines from
  unstructured text.
\newblock {\em IEEE transactions on visualization and computer graphics},
  22(1):300--309, 2015.

\bibitem{Galbrun2022a}
E.~Galbrun.
\newblock The minimum description length principle for pattern mining: a
  survey.
\newblock {\em Data Mining and Knowledge Discovery}, 36(5):1679--1727, 2022.

\bibitem{Goebl2016a}
S.~Goebl, A.~Tonch, C.~Bohm, and C.~Plant.
\newblock {MeGS}: {Partitioning} {Meaningful} {Subgraph} {Structures} {Using}
  {Minimum} {Description} {Length}.
\newblock In {\em Proceedings of {IEEE} {International} {Conference} on {Data}
  {Mining}}, pp. 889--894. IEEE, 2016.

\bibitem{gordevivcius2009parsimonious}
J.~Gordevi{\v{c}}ius, J.~Gamper, and M.~B{\"o}hlen.
\newblock Parsimonious temporal aggregation.
\newblock In {\em Proceedings of the 12th International Conference on Extending
  Database Technology: Advances in Database Technology}, pp. 1006--1017, 2009.

\bibitem{gschwandtner2012taxonomy}
T.~Gschwandtner, J.~G{\"a}rtner, W.~Aigner, and S.~Miksch.
\newblock A taxonomy of dirty time-oriented data.
\newblock In {\em International Conference on Availability, Reliability, and
  Security}, pp. 58--72. Springer, 2012.

\bibitem{hadlak2015survey}
S.~Hadlak, H.~Schumann, and H.-J. Schulz.
\newblock A survey of multi-faceted graph visualization.
\newblock In {\em EuroVis (STARs)}, pp. 1--20, 2015.

\bibitem{jones2016}
D.~Jones.
\newblock Dow jones - 10 year daily chart.

\bibitem{keogh2001dimensionality}
E.~Keogh, K.~Chakrabarti, M.~Pazzani, and S.~Mehrotra.
\newblock Dimensionality reduction for fast similarity search in large time
  series databases.
\newblock {\em Knowledge and information Systems}, 3:263--286, 2001.

\bibitem{Krstajic2011}
M.~Krstajic, E.~Bertini, and D.~Keim.
\newblock Cloudlines: Compact display of event episodes in multiple
  time-series.
\newblock {\em IEEE Transactions on Visualization and Computer Graphics},
  17(12):2432--2439, 2011. \href{https://doi.org/10.1109/TVCG.2011.179}
{doi: {{%
10\hspace{.1pt}\discretionary{.}{%
}{.}\hspace{.4pt}1109\discretionary{/}{%
}{/}TVCG\hspace{.1pt}\discretionary{.}{%
}{.}\hspace{.4pt}2011\hspace{.1pt}\discretionary{.}{%
}{.}\hspace{.4pt}179}}}


\bibitem{lelewer1987data}
D.~A. Lelewer and D.~S. Hirschberg.
\newblock Data compression.
\newblock {\em ACM Computing Surveys (CSUR)}, 19(3):261--296, 1987.

\bibitem{Li1995a}
H.~Li and N.~Abe.
\newblock Generalizing case frames using a thesaurus and the mdl principle.
\newblock {\em Computational linguistics}, 24(2):217--244, 1995.

\bibitem{lin2003symbolic}
J.~Lin, E.~Keogh, S.~Lonardi, and B.~Chiu.
\newblock A symbolic representation of time series, with implications for
  streaming algorithms.
\newblock In {\em Proceedings of the 8th ACM SIGMOD workshop on Research issues
  in data mining and knowledge discovery}, pp. 2--11, 2003.

\bibitem{lin2007experiencing}
J.~Lin, E.~Keogh, L.~Wei, and S.~Lonardi.
\newblock Experiencing sax: a novel symbolic representation of time series.
\newblock {\em Data Mining and knowledge discovery}, 15:107--144, 2007.

\bibitem{liu2022visual}
Y.~Liu, M.~Hu, R.~Zhang, T.~Xu, Y.~Wang, and Z.~Zhou.
\newblock Visual aggregation of large multivariate networks with
  attribute-enhanced representation learning.
\newblock {\em Neurocomputing}, 494:320--335, 2022.

\bibitem{Liu2020a}
Y.~Liu and T.~Jiang.
\newblock A {Visualization} {Analysis} {Approach} for {Logistics} {Customer}
  {Maintenance}.
\newblock In {\em Proceedings of {Green}, {Pervasive}, and {Cloud} {Computing}
  {Workshops}}, pp. 18--30, 2020.

\bibitem{munzner2015visualization}
T.~Munzner.
\newblock {\em Visualization Analysis and Design}.
\newblock AK Peters Visualization Series. CRC Press, 2015.

\bibitem{offenwanger2023timesplines}
A.~Offenwanger, M.~Brehmer, F.~Chevalier, and T.~Tsandilas.
\newblock Timesplines: Sketch-based authoring of flexible and idiosyncratic
  timelines.
\newblock {\em IEEE Transactions on Visualization and Computer Graphics}, 2023.

\bibitem{pratt2002search}
K.~B. Pratt and E.~Fink.
\newblock Search for patterns in compressed time series.
\newblock {\em International Journal of Image and Graphics}, 2(01):89--106,
  2002.

\bibitem{rakthanmanon2012}
T.~Rakthanmanon, E.~J. Keogh, S.~Lonardi, and S.~Evans.
\newblock {MDL}-based time series clustering.
\newblock {\em Knowledge and Information Systems}, 33(2):371--399, 2012.

\bibitem{Rissanen1983}
J.~Rissanen.
\newblock A universal prior for integers and estimation by minimum description
  length.
\newblock {\em The Annals of statistics}, 11(2):416--431, 1983.

\bibitem{rodeh1981linear}
M.~Rodeh, V.~R. Pratt, and S.~Even.
\newblock Linear algorithm for data compression via string matching.
\newblock {\em Journal of the ACM (JACM)}, 28(1):16--24, 1981.

\bibitem{saraiya2005visualization}
P.~Saraiya, P.~Lee, and C.~North.
\newblock Visualization of graphs with associated timeseries data.
\newblock In {\em IEEE Symposium on Information Visualization, 2005. INFOVIS
  2005.}, pp. 225--232. IEEE, 2005.

\bibitem{shen2006visualization}
H.-W. Shen.
\newblock Visualization of large scale time-varying scientific data.
\newblock In {\em Journal of Physics: Conference Series}, vol.~46, p. 535. IOP
  Publishing, 2006.

\bibitem{sherstinsky2020fundamentals}
A.~Sherstinsky.
\newblock Fundamentals of recurrent neural network (rnn) and long short-term
  memory (lstm) network.
\newblock {\em Physica D: Nonlinear Phenomena}, 404:132306, 2020.

\bibitem{shmulevich2000measures}
I.~Shmulevich and D.-J. Povel.
\newblock Measures of temporal pattern complexity.
\newblock {\em Journal of New Music Research}, 29(1):61--69, 2000.

\bibitem{smith2002tutorial}
L.~I. Smith.
\newblock A tutorial on principal components analysis.
\newblock 2002.

\bibitem{tkachev2019local}
G.~Tkachev, S.~Frey, and T.~Ertl.
\newblock Local prediction models for spatiotemporal volume visualization.
\newblock {\em IEEE Transactions on Visualization and Computer Graphics},
  27(7):3091--3108, 2019.

\bibitem{Veras2017a}
R.~Veras and C.~Collins.
\newblock Optimizing {Hierarchical} {Visualizations} with the {Minimum}
  {Description} {Length} {Principle}.
\newblock {\em IEEE Transactions on Visualization and Computer Graphics},
  23(1):631--640, 2017.

\bibitem{Wang2018linechart}
Y.~Wang, F.~Han, L.~Zhu, O.~Deussen, and B.~Chen.
\newblock Line graph or scatter plot? automatic selection of methods for
  visualizing trends in time series.
\newblock {\em IEEE Transactions on Visualization and Computer Graphics},
  24(2):1141--1154, 2018. \href{https://doi.org/10.1109/TVCG.2017.2653106}
{doi: {{%
10\hspace{.1pt}\discretionary{.}{%
}{.}\hspace{.4pt}1109\discretionary{/}{%
}{/}TVCG\hspace{.1pt}\discretionary{.}{%
}{.}\hspace{.4pt}2017\hspace{.1pt}\discretionary{.}{%
}{.}\hspace{.4pt}2653106}}}


\bibitem{wu2017ittvis}
Y.~Wu, J.~Lan, X.~Shu, C.~Ji, K.~Zhao, J.~Wang, and H.~Zhang.
\newblock ittvis: Interactive visualization of table tennis data.
\newblock {\em IEEE transactions on visualization and computer graphics},
  24(1):709--718, 2017.

\bibitem{yuan2020evaluation}
J.~Yuan, S.~Xiang, J.~Xia, L.~Yu, and S.~Liu.
\newblock Evaluation of sampling methods for scatterplots.
\newblock {\em IEEE Transactions on Visualization and Computer Graphics},
  27(2):1720--1730, 2020.

\bibitem{Zhao2019CAE}
X.~Zhao, X.~Han, W.~Su, and Z.~Yan.
\newblock Time series prediction method based on convolutional autoencoder and
  lstm.
\newblock In {\em 2019 Chinese Automation Congress (CAC)}, pp. 5790--5793,
  2019. \href{https://doi.org/10.1109/CAC48633.2019.8996842}
{doi: {{%
10\hspace{.1pt}\discretionary{.}{%
}{.}\hspace{.4pt}1109\discretionary{/}{%
}{/}CAC48633\hspace{.1pt}\discretionary{.}{%
}{.}\hspace{.4pt}2019\hspace{.1pt}\discretionary{.}{%
}{.}\hspace{.4pt}8996842}}}


\end{thebibliography}

\end{document}